\documentclass[a4paper,11pt]{article}
\usepackage{jcappub}

\usepackage[dvipsnames,svgnames]{xcolor}
\usepackage[numbers,sort&compress]{natbib}
\usepackage[utf8]{inputenc}
\usepackage{amsmath,amssymb,amsfonts,amsthm}
\usepackage{tabularx}
\usepackage{multirow}
\newcolumntype{Y}{>{\centering\arraybackslash}X}
\usepackage{url}
\usepackage[colorlinks=true]{hyperref}
\usepackage{graphicx}
\usepackage[english]{babel}
\title{Sterile-neutrino matter effects on neutrino oscillations at long-baseline experiments}

\author[a]{Carolina Arbeláez,}
\author[b]{David V. Forero,}
\author[c]{Óscar Zapata}

\affiliation[a]{Universidad Técnica Federico Santa María and Centro Científico Tecnológico de Valparaíso CCTVal, Casilla 110-V, Valparaíso, Chile}
\affiliation[b]{Instituto de Ciencias Básicas, Universidad de Medellín, Carrera 87 N° 30–65, Medellín, Colombia}
\affiliation[c]{Instituto de Física, Universidad de Antioquia\\
Calle 70 \# 52-21, Apartado Aéreo 1226, Medellín, Colombia}

\emailAdd{carolina.arbelaez@usm.cl}
\emailAdd{dvanegas@udemedellin.edu.co}
\emailAdd{oalberto.zapata@udea.edu.co}

\abstract{In this work we have considered the case of a sub-eV sterile neutrino endowed with a new interaction with ordinary baryonic matter, which modifies the neutrino-matter interaction Hamiltonian and therefore the neutrino oscillations in the $3+1$ framework. 
We have studied the impact of the sterile-matter interaction strength in a DUNE-like experiment as a representative long-baseline experimental setup. We performed a sensitivity analysis of the expected neutral current events at the DUNE-like experiment far detector. 
This signal depends on nontrivial correlations among the $3+1$ sterile parameters and the sterile interaction strength. In particular, a sizeable sterile matter interaction can suppress, rather than enhance, the conversion expected in the standard $3+1$ scenario. 
Besides amplitude cancellations at probability level, we found there is a significant potential to probe the sterile interaction strength in the parameter region $\Delta m^2_{41}\lesssim 10^{-3}\,\text{eV}^2$ for the sterile-mixing configurations considered, assuming a benchmark level of systematic uncertainties.  
We consider a $U(1)_B$ realization mediated by a light $Z^{'}$ gauge boson and reinterpret existing collider and fixed-target mediator searches to constrain some scenarios of such a realization. 
}

\begin{document}
\begin{flushright}
\end{flushright}
    \maketitle

\section{Introduction}\label{sec:intro}
The search for light sterile neutrinos~\cite{Dasgupta:2021ies, Acero:2022wqg} remains an important component of the experimental neutrino program. On one hand, accelerator, reactor, and atmospheric-neutrino experiments have probed active-sterile oscillations over a broad range of mass-squared splittings, with no conclusive evidence for an additional neutrino state~\cite{LSND:2001aii,MiniBooNE:2013uba, MiniBooNE:2020pnu, Kaether:2010ag, SAGE:2009eeu, Barinov:2022wfh, MicroBooNE:2025nll}. On the other hand, long-baseline neutrino experiments provide complementary opportunities to investigate active--sterile conversion, particularly neutral-current measurements~\cite{MINOS:2008ccf,MINOS:2011ysd,NOvA:2017geg,NOvA:2021smv,NOvA:2024imi} provide an important avenue for accessing the sterile-tau mixing~\cite{Coloma:2017ptb}. The recent NOvA dual-baseline analysis~\cite{NOvA:2026ksk}, combining near- and far-detector data collected in neutrino- and antineutrino-beam modes, illustrates this capability by placing constraints on sterile-neutrino mixing within the conventional $3+1$ framework for $\Delta m_{41}^2\gtrsim \Delta m_{31}^{2}$. 

In scenarios with additional flavor neutrino states, like the $3+1$, these have to be sterile, i.e., have no direct Standard Model (SM) weak interactions. However, the sterile character does not preclude the possibility of having a sterile neutrino interacting with matter via, for instance, a vector mediator of a new gauge symmetry~\cite{Gondolo:2011eq, Pospelov:2011ha, Kopp:2014fha}. 
Such interactions generate an additional effective matter potential through coherent forward scattering. This contribution modifies the neutrino propagation Hamiltonian, leading to oscillation patterns that differ substantially from those predicted in the conventional $3+1$ scenario~\cite{Karagiorgi:2012kw,Denton:2018dqq, Liao:2018mbg, Chatterjee:2026ctb}.  

In this work, we study the impact of active-to-sterile oscillations within 3+1 scenarios featuring a sterile-neutrino matter interaction, characterized by the effective dimensionless interaction parameter $\epsilon_{ss}$.  In particular, we consider the regime $\Delta m_{41}^{2}\lesssim\Delta m_{31}^{2}$ where the corresponding oscillation phase leaves signals at the far detector of long-baseline neutrino experiments. The Deep Underground Neutrino Experiment (DUNE)~\cite{DUNE:2020lwj, DUNE:2020ypp} constitutes an especially suitable instrument to investigate these scenarios~\cite{DUNE:2020fgq, Denton:2022pxt}. In this regime there is a non-trivial interplay between the sterile-active mixings, one of the physical sterile CP-violating phases (after neglecting the sterile-electron neutrino mixing), and the sterile matter potential strength $\epsilon_{ss}$. We derive a semi-analytical expression for the sterile appearance probability $P_{\mu s}$ that clarifies the origin of the relevant interference and amplitude cancellation effects. We also calculate numerically the probabilities using the complete four-flavor Hamiltonian under the stated benchmark assumptions, and perform a sensitivity analysis based on the neutral-current events expected at a DUNE-like far detector, extending the analyses presented in Ref.~\cite{Coloma:2017ptb}.

A concrete realization of the new matter potential is provided by a baryonic sterile-neutrino model, in which a neutrino sterile under the Standard Model is charged under a new $U(1)_B$ gauge symmetry~\cite{Gondolo:2011eq, Pospelov:2011ha, Kopp:2014fha}. The associated gauge boson $Z'$ couples to quarks and to the sterile neutrino, since the SM leptons remain neutral under $U(1)_B$.  We confront representative realizations of the sterile-sector matter effects studied at DUNE with existing mediator searches~\cite{Dror:2017ehi, Dror:2017nsg, Ilten:2018crw, Baruch:2022esd}. The resulting comparison shows that these searches restrict some realizations of the matter interaction, while leaving parameter regions unexcluded.

The paper is organized as follows. Section~\ref{sec:prob} introduces the oscillation framework and presents the semianalytical and numerical results for the transition probabilities. In Section~\ref{sec:results}, we describe our implementation of a DUNE-like experimental setup and discuss the sensitivity results. Section~\ref{sec:Model} presents the baryonic sterile-neutrino model, the effective matter interaction and the relevant experimental constraints. %
We conclude in Section~\ref{sec:conclusions}.

\section{Neutrino oscillations with sterile-neutrino matter interactions}\label{sec:prob}
We consider a light sterile neutrino, working in the flavor basis $(\nu_e,\nu_\mu,\nu_\tau,\nu_s)^T$ and the corresponding mass basis $(\nu_1,\nu_2,\nu_3,\nu_4)^T$. The neutrino flavor evolution is governed by the effective Hamiltonian
\begin{align}
H_{\rm flavor} = H_{\rm vac} + H_{\rm mat},
\end{align}
where the vacuum contribution is
\begin{align}
H_{\rm vac} = \frac{1}{2E_\nu} \, U
\operatorname{diag}\left[0,\Delta m_{21}^2,\Delta m_{31}^2,\Delta m_{41}^2\right]U^\dagger.
\end{align}
Here, $\Delta m_{ij}^2\equiv m_i^2-m_j^2$ are the mass-squared differences, $E_\nu$ is the neutrino energy and $U$ is the extension of the standard  $3\times3$ lepton mixing matrix to a $4\times4$ unitary matrix, which relates the flavor and mass neutrino eigenstates as
\begin{align}\label{eq:Umatrix}
|\nu_\alpha\rangle=\sum_{i=1}^{4}U_{\alpha i}^\ast|\nu_i\rangle,
\qquad
\alpha=e,\mu,\tau,s\,.
\end{align}
This $U$ matrix can be parameterized as a sequence of elementary $4 \times 4$ complex planar rotations,
\begin{equation}
    U = R_{34}\, \tilde{R}_{24}\, \tilde{R}_{14}\, R_{23}\, \tilde{R}_{13}\, R_{12},
\end{equation}
where $R_{ij}$ and $\tilde{R}_{ij}$ represent real and complex $4 \times 4$ rotation matrices, respectively, corresponding to the mixing angle $\theta_{ij}$. The non-trivial action on the $(i, j)$ sub-block is governed by the $2 \times 2$ submatrices
\begin{equation}
    R_{ij}^{2\times 2} = \begin{pmatrix} c_{ij} & s_{ij} \\ -s_{ij} & c_{ij} \end{pmatrix}, \qquad 
    \tilde{R}_{ij}^{2\times 2} = \begin{pmatrix} c_{ij} & \tilde{s}_{ij} \\ -\tilde{s}_{ij}^* & c_{ij} \end{pmatrix},
\end{equation}
with the short-hand definitions:
\begin{equation}
    c_{ij} \equiv \cos\theta_{ij}, \qquad 
    s_{ij} \equiv \sin\theta_{ij}, \qquad 
    \tilde{s}_{ij} \equiv s_{ij} e^{-i\delta_{ij}}.
\end{equation}
Within this convention, $\theta_{i4}$ denote the additional mixing angles involving the sterile state, while $\delta_{14}$ and $\delta_{24}$ represent the two extra CP-violating phases\footnote{We do not take into account the Majorana CP-phases since neutrino oscillations are not affected by their presence. }. 
The complex phase attached to the $\tilde{R}_{13}$ rotation is the standard three-generation CP-violating phase, $\delta_{13} \equiv \delta_{CP}$. 

For the matter contribution, after subtracting the common neutral-current term for active neutrinos, we use
\begin{align}
H_{\rm mat} = \operatorname{diag}\left[V_{\rm CC},\,0,\,0,\,V_s-V_{\rm NC}\right],
\end{align}
with $V_{\rm CC} = \sqrt{2} G_F\, N_e$, $V_{\rm NC} = -\frac{\sqrt{2}}{2} G_F\, N_n$, and $N_e$, $N_n$ being the electron and neutron number density of the background matter. For terrestrial matter ($N_n\simeq N_e$), $V_{\rm NC}\approx -V_{\rm CC}/2$, with
\begin{align}
    V_{\rm CC}=3.78\times10^{-14}\,{\rm eV}\left(\frac{\rho}{{\rm g}/{\rm cm}^3}\right).
\end{align}
For the new sterile potential $V_s$, we consider an effective low-energy baryonic interaction between the sterile neutrino and nucleons, 
\begin{align}\label{eq:Leff}
    \mathcal{L}_{\nu_s-{\rm nucl}}=-\sqrt{2}\,G_F\,\epsilon_{ss}\left[\bar\nu_s\gamma^\mu P_L\nu_s\right]\left[\bar p\gamma_\mu p+ \bar n\gamma_\mu n\right],
\end{align}
which can be realized via a sterile-neutrino matter interaction mediated by a new massive gauge boson, as is discussed in Sec.~\ref{sec:Model}. 
The resulting coherent forward-scattering potential is 
\begin{align}
    V_s&=\sqrt{2}\,G_F\,N_{\rm nucl}\,\epsilon_{ss}=\,\epsilon_{ss}\,V_{\rm CC}/Y_e\approx \,2\,\epsilon_{ss}\,V_{\rm CC}, 
\end{align}
where $N_{\rm nucl}$ is the nucleon number density and $Y_e$ the number of electrons per nucleon ($Y_e\approx 1/2$ in Earth matter). 
Thus, the effective matter Hamiltonian becomes
\begin{align}
H_{\rm mat}= \operatorname{diag}\left[1,\,0,\,0,\,\,2\epsilon_{ss}+\tfrac{1}{2}\right]V_{\rm CC}.
\end{align}

The oscillation probability for a neutrino produced in the flavor state $|\nu_\alpha\rangle$ and detected as $|\nu_\beta\rangle$ after propagating a distance $L$ is obtained by diagonalizing the effective Hamiltonian,
\begin{equation}
H_{\rm flavor}=\widetilde{U}\,
{\rm diag}\left[\lambda_1,\lambda_2,\lambda_3,\lambda_4\right]\,
\widetilde{U}^\dagger,
\end{equation}
where $\lambda_i$ are the effective eigenvalues in matter and $\widetilde{U}$ is the corresponding effective mixing matrix. The transition probability $P_{\nu_\alpha\rightarrow\nu_\beta}\equiv|\langle\nu_\beta|\nu_\alpha(t)\rangle|^2$ is given by
\begin{equation}
P_{\nu_\alpha\rightarrow\nu_\beta}(L)=
\left|\sum_j \widetilde{U}_{\alpha j}^{*}\, \widetilde{U}_{\beta j}\, e^{-i\lambda_j L} \right|^2.
\label{eq:Pab_matter}
\end{equation}

\subsection{Semianalytical estimates}
In order to gain some insight into the impact of the sterile-neutrino matter interaction on active-to-sterile neutrino oscillations, we derive a semi-analytical expression for the oscillation probability. To this end, we exploit the eigenvector–eigenvalue identity and its generalization in terms of the adjugate of the Hamiltonian~\cite{Denton:2019ovn,Denton:2019pka,Abdullahi:2022fkh}, which allows us to calculate the oscillation probability without explicitly determining the eigenvectors of the effective Hamiltonian. 
For this aim, we neglect $\Delta m_{21}^2$, set $\theta_{14}=0$~\footnote{Throughout this work, we set \(\theta_{14}=0\) to focus on sterile mixing involving the muon and tau flavors.} and retain the new sterile matter potential while neglecting the ordinary matter potentials $V_{\rm CC}$ and $V_{\rm NC}$. This approximation is intended to reveal the leading interference and phase-dependent effects when $|V_s|$ is sufficiently large compared with the ordinary matter potentials\footnote{The probability and sensitivity results presented below are obtained from the full numerical Hamiltonian using {\tt GLoBES}~\cite{Huber:2004ka, Huber:2007ji}. In particular, the full numerical calculation retains the SM matter terms.}.

Under these assumptions, the degeneracy of the first two vacuum mass eigenstates allows one linear combination to decouple from the sterile matter potential. The nontrivial part of the Hamiltonian can therefore be reduced to a three-dimensional subspace.
Defining 
\begin{equation}
    \Delta\equiv\frac{\Delta m_{31}^2}{2E},
    \qquad
    \eta\equiv\frac{\Delta m_{41}^2}{\Delta m_{31}^2},
    \qquad
    A\equiv\frac{V_s}{\Delta},
    \label{eq:semi-definitions}
\end{equation}
the characteristic polynomial of the Hamiltonian in the remaining three-dimensional subspace, expressed in terms of its invariants, takes the form
\begin{equation}\label{eq:cubic-general-delta24}
    p(x)=x^3-(1+\eta+A)x^2+\left[\eta+A(1+\eta-a_3-\eta a_4)\right]x - 
    A\,\eta\, a_0\,.
\end{equation}
Here, the three nontrivial matter eigenvalues $\lambda_i$, are expressed as $\lambda_i=\Delta\, x_i$, where the dimensionless eigenvalues $x_i$ are the three real roots of $p(x)$. The coefficients $a_0$, $a_3$ and $a_4$ are defined as
\begin{align}\nonumber
    a_3&\equiv |U_{s3}|^2=c_{13}^2\big[s_{34}^2c_{23}^2+c_{34}^2s_{24}^2s_{23}^2+2s_{34}c_{34}s_{24}s_{23}c_{23}\cos\delta_{24}\big],\\
    a_4&\equiv |U_{s4}|^2=c_{34}^2c_{24}^2,\qquad
    a_0\equiv1-a_3-a_4,
    \label{eq:a-definitions}
\end{align}

Using spectral decomposition, the appearance probability can be written in compact form
\begin{align}\label{eq:Pmus-general-delta24}
    P_{\mu s}=\,&
    -4\sum_{i<j}\operatorname{Re}\!\left(C_iC_j^*\right)
    \sin^2\!\left[\frac{\Delta(x_i-x_j)L}{2}\right]+
    2\sum_{i<j}\operatorname{Im}\!\left(C_iC_j^*\right)
    \sin\!\left[\Delta(x_i-x_j)L\right], 
\end{align}
where the coefficients $C_i$ are given by
\begin{equation}
    C_i=\frac{(r_3+\eta r_4)x_i-\eta(r_3+r_4)}{p'(x_i)},
\label{eq:Ci-general-delta24}
\end{equation}
with
\begin{equation}
    r_3\equiv U_{s3}U_{\mu3}^*=-c_{24}c_{13}^2s_{23}
    \left(s_{34}c_{23}+c_{34}s_{24}s_{23}e^{i\delta_{24}}\right),\,\,\,
    r_4\equiv U_{s4}U_{\mu4}^*=c_{34}c_{24}s_{24}e^{i\delta_{24}},
    \label{eq:r3-r4-def}
\end{equation}
and $p\prime(x)$ denoting the derivative of $p(x)$. 

All the dependence on the matter-modified oscillation frequencies is encoded in the three roots $x_i$, while the $\delta_{24}$-phase dependence of the oscillation amplitudes is contained in the generally complex coefficients $C_i$.
Notice that the effective eigenvalues depend on $\delta_{24}$ only through $\cos\delta_{24}$. Thus, the spectra for $\delta_{24}=+\pi/2$ and $-\pi/2$ are identical, whereas $\delta_{24}=0$ and $\pi$ in general lead to different matter eigenvalues.

The choices $\delta_{24}=0,\pm\tfrac{\pi}{2},\pi$, exhibit two qualitatively different structures. For $\delta_{24}=0$ or $\pi$, all the mixing-matrix elements entering Eq.~\eqref{eq:r3-r4-def} are real. Consequently, the
coefficients $C_i$ are real and the second term in Eq.~\eqref{eq:Pmus-general-delta24} vanishes. The probability reduces to
\begin{equation}
    P_{\mu s}=-4\sum_{i<j}C_iC_j\sin^2\!\left[\frac{\Delta(x_i-x_j)L}{2}\right], \qquad \delta_{24}=0,\pi .
\label{eq:Pmus-delta-zero-pi}
\end{equation}
However, the two cases are physically distinct. In particular, the interference term in $a_3$ changes sign,
\begin{align}
    a_3(0)=c_{13}^2\left(s_{34}c_{23}+c_{34}s_{24}s_{23}\right)^2,&\qquad
    a_3(\pi)=c_{13}^2\left(s_{34}c_{23}-c_{34}s_{24}s_{23}\right)^2,
    \label{eq:a3-zero-pi}
\end{align}
so both the matter eigenvalues and the oscillation amplitudes can differ substantially between $\delta_{24}=0$ and $\pi$. In particular, for $\delta_{24}=\pi$, the sterile component of the third mass eigenstate is suppressed when
$\tan\theta_{34}\simeq \sin\theta_{24}\tan\theta_{23}\approx \sin\theta_{24}$. 

For $\delta_{24}=\pm\pi/2$, instead, $\cos\delta_{24}=0$ and therefore
\begin{equation}
    a_3\left(+\frac{\pi}{2}\right)=
    a_3\left(-\frac{\pi}{2}\right)
    =c_{13}^2\left(s_{34}^2c_{23}^2+c_{34}^2s_{24}^2s_{23}^2\right).
    \label{eq:a3-pm-pi2}
\end{equation}
It follows that the roots of Eq.~\eqref{eq:cubic-general-delta24}, and hence all matter-modified oscillation frequencies, are identical for the two phases $x_i(\pi/2)=x_i(-\pi/2)$.  At the same time, $r_k(-\pi/2)=r_k^*(\pi/2)$ for $k=3,4$, which implies $C_i(-\pi/2)=C_i^*(+\pi/2)$. Consequently,
\begin{align}
    \operatorname{Re}
    \left(C_iC_j^*\right)_{-\pi/2}=
    \operatorname{Re}\left(C_iC_j^*\right)_{+\pi/2},&
    \qquad    \operatorname{Im}
    \left(C_iC_j^*\right)_{-\pi/2}=
    -\operatorname{Im}\left(C_iC_j^*\right)_{+\pi/2}.
    \label{eq:ReIm-pm-pi2}
\end{align}
The probabilities for $\delta_{24}=\pm\pi/2$ therefore contain the same CP-even contribution and exactly the same oscillation frequencies, whereas the CP-odd interference contribution changes sign
\begin{align}
    P_{\mu s}^{(\pm\pi/2)}=\,&
    -4\sum_{i<j}\operatorname{Re}
    \left(C_iC_j^*\right)_{\pi/2}
    \sin^2\!\left[\frac{\Delta(x_i-x_j)L}{2}\right]
    \nonumber\\
    &\quad\pm2\sum_{i<j}
    \operatorname{Im}\left(C_iC_j^*\right)_{\pi/2}
    \sin\!\left[\Delta(x_i-x_j)L\right],
    \label{eq:Pmus-pm-pi2}
\end{align}
where the upper (lower) sign corresponds to $\delta_{24}=+\pi/2$ ($-\pi/2$). It follows that, for the two maximally CP-violating choices their matter-induced frequencies are the same, and their difference is entirely associated with the sign of the interference term in Eq.~\eqref{eq:Pmus-general-delta24}.

For antineutrinos the corresponding expressions are obtained by complex conjugating the vacuum mixing matrix and reversing the sign of the matter potential, that is, $\delta_{24}\rightarrow-\delta_{24},\,A\rightarrow-A$. 
Thus, the difference between neutrino and antineutrino probabilities arises from both the intrinsic phase dependence and the matter-induced modification of the eigenvalues.

\subsection{Oscillation probabilities}
While conventional sterile-neutrino searches often emphasize short-baseline oscillations, the DUNE-like Far Detector provides an opportunity to probe active-to-sterile conversion over $L=1300$ km through the depletion of neutral-current (NC) events. The quantity relevant for this effect is the total active-sector survival probability, $1-P_{\mu s}=P_{\mu e}+P_{\mu\mu}+P_{\mu\tau}$. We use the complete Hamiltonian, taking $\theta_{14}=0$ and a constant matter density $\rho=2.96\,{\rm g/cm}^3$. The results below concern propagation probabilities; their translation into NC event sensitivity also depends on the DUNE flux, backgrounds, and detector response, as discussed in the following section.

\begin{figure}[t]
    \centering
    \includegraphics[width=0.7\linewidth]{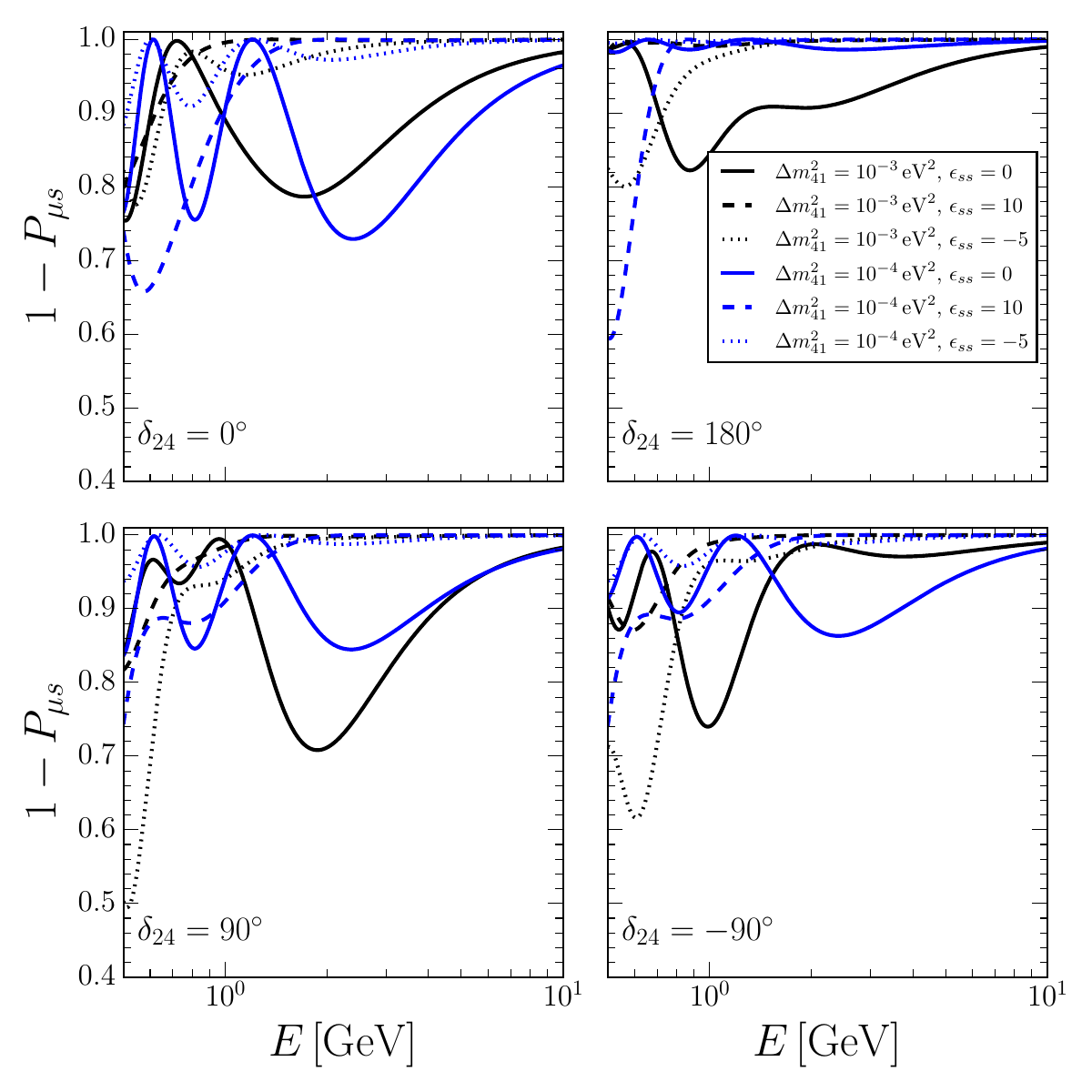}    
    \caption{Total active-sector survival probability $1-P_{\mu s}$ for $\theta_{24}=10^\circ$ and $\theta_{34}=18^\circ$, at $L=1300$~km and $\rho=2.96\,{\rm g/cm}^3$. Blue and black lines correspond to $\Delta m_{41}^2=10^{-4}$ and $10^{-3}\,{\rm eV}^2$, respectively. Solid, dotted, and dashed lines denote $\epsilon_{ss}=0$, $-5$, and $10$, respectively. The four panels show $\delta_{24}=0,180^\circ,90^\circ,-90^\circ$.  }
    \label{fig:1mPmus_eps_p20_A}
\end{figure}

\begin{figure}[t]
    \centering
    \includegraphics[width=0.7\linewidth]{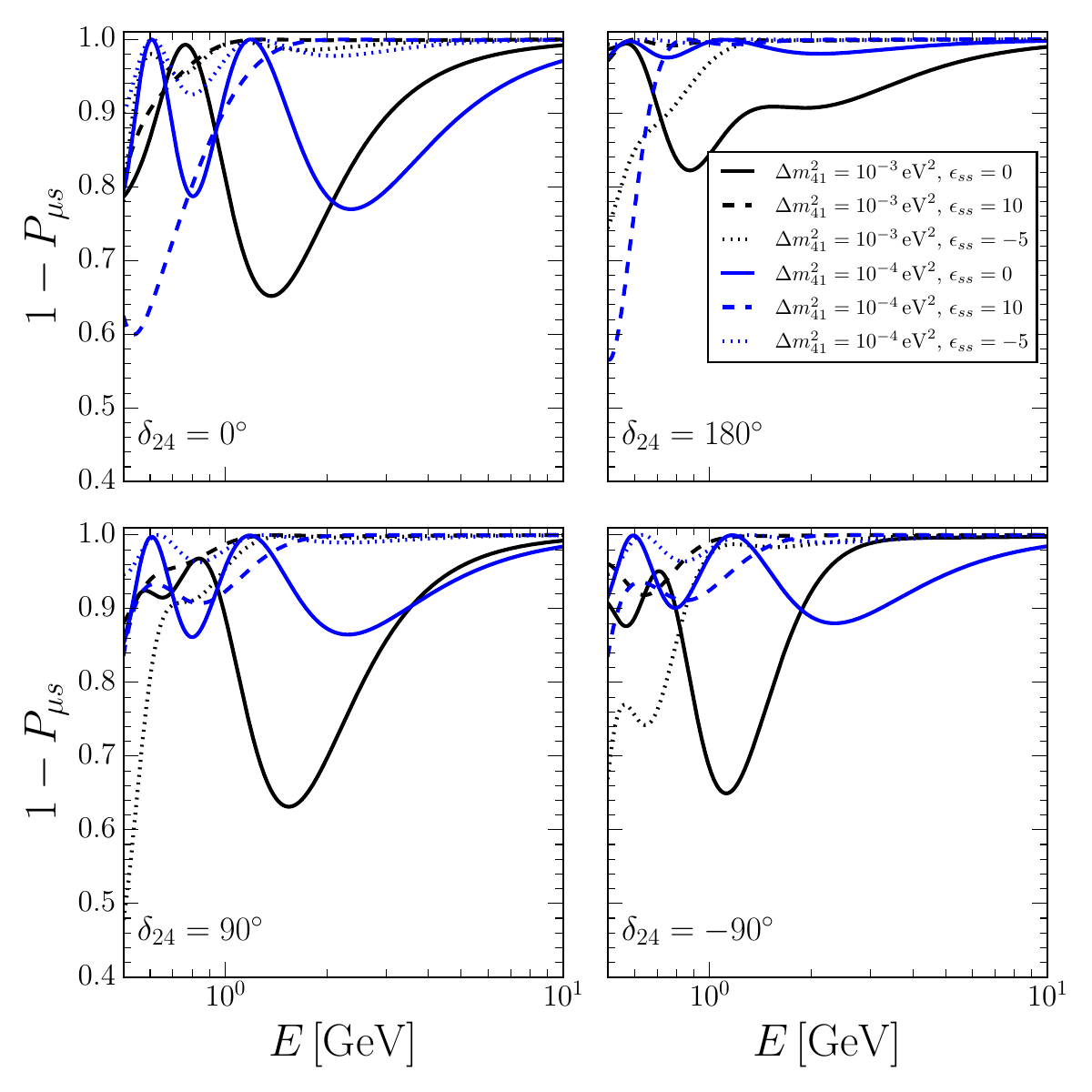}
    \caption{Same as Fig.~\ref{fig:1mPmus_eps_p20_A}, but for $\theta_{24}=18^\circ$ and $\theta_{34}=10^\circ$.}
    \label{fig:1mPmus_eps_p20_B}
\end{figure}

To illustrate the interplay between sterile mass splitting, mixing angles, and matter potential, we consider $\Delta m_{41}^2=10^{-4},10^{-3}\,{\rm eV}^2$ and $\epsilon_{ss}=0,-5,10$. The mixing-angle benchmarks are $(\theta_{24},\theta_{34})=(10^\circ,18^\circ)$ and $(18^\circ,10^\circ)$ in Figs.~\ref{fig:1mPmus_eps_p20_A} and \ref{fig:1mPmus_eps_p20_B}, respectively. The top panels correspond to $\delta_{24}=0,180^\circ$, whereas the bottom panels correspond to $\delta_{24}=\pm 90^\circ$. These choices probe the small-$\Delta m_{41}^2$ region, in which the effects of the atmospheric splitting and sterile-sector matter interactions can be particularly important. Existing bounds in the $(\Delta m_{41}^2,\sin^2\theta_{24})$ and $(\Delta m_{41}^2,\sin^2\theta_{34})$ planes, such as those from NOvA~\cite{NOvA:2024imi,NOvA:2026ksk}, MINOS/MINOS+~\cite{MINOS:2016viw}, and T2K~\cite{T2K:2019efw}, provide a useful point of comparison, but limits obtained under the standard $3+1$ framework cannot be directly imposed on scenarios with a new sterile matter potential.

Let us first discuss the standard $3+1$ case, $\epsilon_{ss}=0$ (solid lines), retaining ordinary matter effects. The behavior of the solid curves can be understood by comparing the oscillation phases associated with the atmospheric and sterile mass-squared splittings. For the DUNE baseline, $L=1300$ km, and a representative
energy $E_\nu=2.5$ GeV, we obtain $\Delta\,L \simeq 3.29$ whereas $\eta\,\Delta\,L \simeq 0.13\,(1.32)$ for $\Delta m_{41}^2=10^{-4}\,{\rm eV}^2\,(10^{-3}\,{\rm eV}^2$). 
Therefore, for the smaller sterile mass-squared splitting, the oscillations driven by $\Delta m_{31}^2$ are close to their first maximum, while those associated with $\Delta m_{41}^2$ are strongly suppressed. 
For $\Delta m_{41}^2=10^{-3}\,{\rm eV}^2$, instead, the sterile oscillation phase is no longer small. 

The CP-phase dependence is especially pronounced when comparing $\delta_{24}=0$ and $180^\circ$, which correspond to constructive and destructive interference, respectively, in $U_{s3}$ (see~Eq.~\eqref{eq:a3-zero-pi}). 
For $\delta_{24}=180^\circ$, the combination $s_{34}c_{23}-c_{34}s_{24}s_{23}$ is relatively small for both mixing-angle benchmarks. This accounts for the nearly complete suppression of active-to-sterile conversion along the blue solid curves in the upper-right panels. For $\Delta m_{41}^2=10^{-3}\,{\rm eV}^2$, the contribution from the fourth mass eigenstate is no longer negligible, and an appreciable depletion can persist even at $\delta_{24}=180^\circ$. 
The comparison between the figures also shows the effect of varying the sterile mixing angles. For $\Delta m_{41}^2=10^{-3}\,{\rm eV}^2$ and $\delta_{24}=0$, Fig.~\ref{fig:1mPmus_eps_p20_B} displays a deeper depletion than Fig.~\ref{fig:1mPmus_eps_p20_A}. 

Introducing a nonzero sterile-neutrino matter interaction markedly changes the oscillation patterns. The dotted and dashed curves in both figures show that $\epsilon_{ss}=-5$ and $10$ generally suppress active-to-sterile conversion across much of the GeV energy range, although pronounced structures remain at lower energies. The physical scale of this effect is characterized by the parameter $A$ defined in Eq.~\eqref{eq:semi-definitions}. For the density adopted here,
\begin{align}\label{eq:A-numeric}
A\simeq 0.18\,\epsilon_{ss}\left(\frac{E_\nu}{{\rm GeV}}\right).
\end{align}
Hence, $|A|$ becomes of order unity within the energy interval displayed and $|\epsilon_{ss}|\sim 1-10$. When the magnitude of the sterile matter potential dominates the vacuum oscillation scales, matter-induced separation of the predominantly sterile state generally reduces its effective mixing with the active sector. This provides an interpretation of the broad suppression of $P_{\mu s}$, especially at energies above the lowest-energy oscillation features. At sufficiently high energy, however, $1-P_{\mu s}$ also approaches unity in the standard $3+1$ case as the oscillation phases decrease; the physically relevant distinction lies in the location and depth of the depletion features at finite energy.

The suppression is not symmetric under $\epsilon_{ss}\rightarrow-\epsilon_{ss}$. In particular, the negative-potential curves exhibit localized regions of stronger conversion below approximately $1$ GeV, with a marked dependence on $\delta_{24}$. 

Finally, the two maximally CP-violating cases, $\delta_{24}=\pm\pi/2$, lead to visibly different probabilities. Within the semi-analytical approximation, the oscillation frequencies are identical for these phase choices, while the CP-odd interference term changes sign, as shown in Eq.~\eqref{eq:Pmus-pm-pi2}. This accounts for their different depletion patterns and illustrates how phase-dependent interference remains relevant in the presence of a sterile matter potential. Together, the two figures demonstrate that the DUNE NC depletion signal depends on nontrivial correlations among $\Delta m_{41}^2$, $\theta_{24}$, $\theta_{34}$, $\delta_{24}$, and $\epsilon_{ss}$. In particular, a sizeable sterile matter interaction can suppress, rather than enhance, the conversion expected in the standard $3+1$ scenario. The implications for the experimental sensitivity are examined in the following section.

\section{Sensitivity Results}\label{sec:results}
For our sensitivity analysis, we adopt a DUNE-like experimental setup based on the DUNE technical design report (TDR)~\cite{DUNE:2020ypp}, modifying its implementation in the GLoBES package~\cite{Huber:2004ka, Huber:2007ji} from the one released in Refs.~\cite{DUNE:2016ymp,DUNE:2021cuw}. These released files were aimed to reproduce three-flavor sensitivity results where the neutral current channel is considered as a background. Our GLoBES implementation is therefore much closer to the one in Ref.~\cite{Coloma:2017ptb} with an increase in the year exposure. Here we assume a $40$~kt liquid argon far detector fiducial mass operating with a $1.2$~MW beam power, and a 6.5 years of exposure in the neutrino-beam and antineutrino-beam modes, leading to a total exposure of $624$~\,kt$\cdot$MW$\cdot$yr. It is worth mentioning that the level of systematic uncertainties implemented in the GLoBES files released in Refs.~\cite{DUNE:2016ymp,DUNE:2021cuw} considers only total normalization errors in the different samples but not bin-to-bin uncorrelated systematics accounting for bulk systematical uncertainties related to flux and cross-section systematics that affect the shape of the event-energy spectra. We have verified that at least a level of this `shape systematics uncertainties' of the order of the $5\%$ is crucial to reproduce the three-flavor sensitivities reported in the DUNE TDR~\cite{DUNE:2020ypp}. In this work, we consider as a benchmark for the level of systematical uncertainties a $5\%$ relative uncertainty in the form of bin-to-bin uncorrelated systematics (shape systematics in short). 
In our analysis, the new sterile-neutrino matter interaction is included only in neutrino propagation, while the neutral-current event rates are computed assuming SM detection cross sections. Possible additional contributions to neutrino scattering induced by the new mediator are model-dependent and are not considered here.

\begin{figure}[t]
    \centering
    \includegraphics[width=0.8\linewidth]{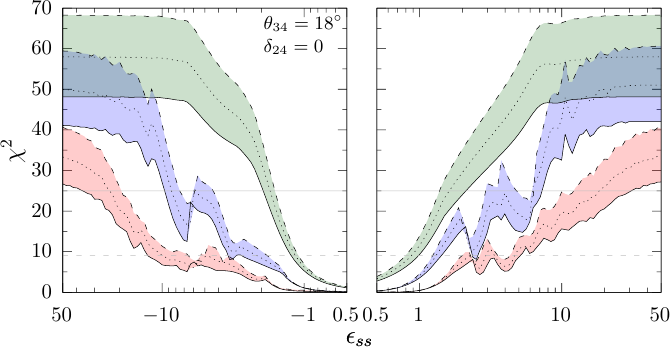}\\
    \includegraphics[width=0.8\linewidth]{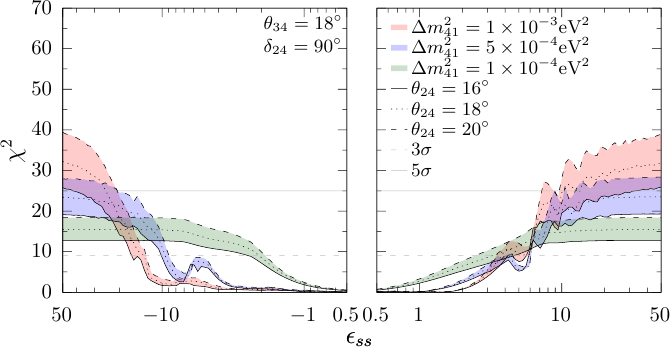}
    \caption{Projected DUNE-like sensitivity to the sterile-sector matter interaction, shown as $\chi^2$ versus $\epsilon_{ss}$, for a total exposure of $624\,{\rm kt\,MW\,yr}$. The reference hypothesis is the $3+1$ scenario with $\epsilon_{ss}=0$. The upper (lower) panels correspond to $\delta_{24}=0$ ($90^\circ$), and the left (right) panels to negative (positive) $\epsilon_{ss}$. We fix $\theta_{34}=18^\circ$; the colors identify $\Delta m_{41}^2=10^{-3},\,5\times10^{-4},\, 10^{-4}\,{\rm eV}^2$, and the line styles denote $\theta_{24}=16^\circ,\,18^\circ,\,20^\circ$. The horizontal lines mark the nominal $3\sigma$ (dashed line) and $5\sigma$ (full line) significance level (for 1 d.o.f). All the test parameters have been minimized over, except for $\epsilon_{ss}$.}
    \label{fig:chi2}
\end{figure}

We begin by investigating DUNE's sensitivity to the additional matter interaction in the sterile sector,
assuming that a light sterile neutrino exists and mixes with the active neutrinos. To this end, we consider the standard $3+1$ scenario, with $\epsilon_{ss}=0$, as the reference hypothesis, and generate the corresponding expected (true) event distributions at the DUNE-like far detector. These distributions are then compared with those obtained for nonzero $\epsilon_{ss}$ values, minimizing a binned Poisson $\chi^2$ test statistic across the reconstructed energy bins with the systematic uncertainties incorporated. We compute and add signal and background events per bin $n_i$ that enter in the following $\chi^2$ function,
\begin{equation}\label{eq:chi2def}
    \chi^2(\vec{\lambda}_{\text{true}},\vec{\lambda}_{\text{test}},\vec{\xi})=2\sum_{i=1}^{N}\left[n_i(\vec{\lambda}_{\text{test}},\vec{\xi})-n_i(\vec{\lambda}_{\text{true}})+n_i(\vec{\lambda}_{\text{true}})\,\text{ln}\left(\frac{n_i(\vec{\lambda}_{\text{true}})}{n_i(\vec{\lambda}_{\text{test}},\vec{\xi})}\right)\right]
\end{equation}
where $n_i(\vec{\lambda})$ are the events at the $i$-bin for a set of true parameters, in this case the sterile parameters $3+1$ with $\epsilon_{ss}=0$, $\vec{\lambda}_{\text{true}}=\{\theta_{24},\theta_{34},\delta_{24},\Delta m^2_{41};0\}$, and similarly, $\vec{\lambda}_{\text{test}}=\{\theta_{24},\theta_{34},\delta_{24},\Delta m^2_{41};\epsilon_{ss}\}$ with $\epsilon_{ss}\ne0$. Systematic uncertainties ($\xi$) are incorporated as nuisance parameters and penalized  with a Gaussian prior added to Eq.~(\ref{eq:chi2def}) to finally compute, 
\begin{equation}\label{eq:chi2min}
\chi^2(\vec{\lambda}_{\text{true}})=\text{Min}_{(\vec{\lambda}_{\text{test}},\vec{\xi})} \left[ \chi^2(\vec{\lambda}_{\text{true}},\vec{\lambda}_{\text{test}},\vec{\xi})+\sum_{k=1}^K\left(\frac{\xi_k}{\sigma_{\xi_k}}\right)^2\right]\,,
\end{equation}
where $\epsilon_{ss}^{\rm test}$ is held fixed during minimization.

For the analysis presented in this work, we fix the three-flavor neutrino oscillation parameters to their best-fit values reported in Ref.~\cite{deSalas:2020pgw}, except for the CP-violating phase, which is set to $\delta_{13}=0$. 
For each fixed value of $\epsilon_{ss}^{\rm test}$, the remaining sterile-neutrino test parameters in $\vec{\lambda}_{\rm test}$ are minimized over, together with the nuisance parameters $\vec{\xi}$, as defined in Eq.~(\ref{eq:chi2min}).

\begin{figure}[t]
    \centering
    \includegraphics[width=0.4\linewidth]{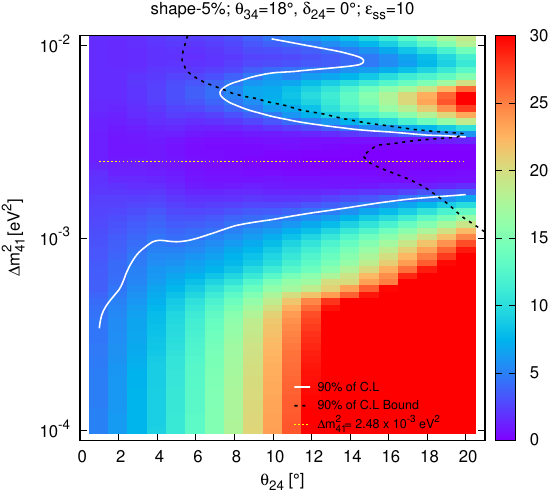}
    \includegraphics[width=0.4\linewidth]{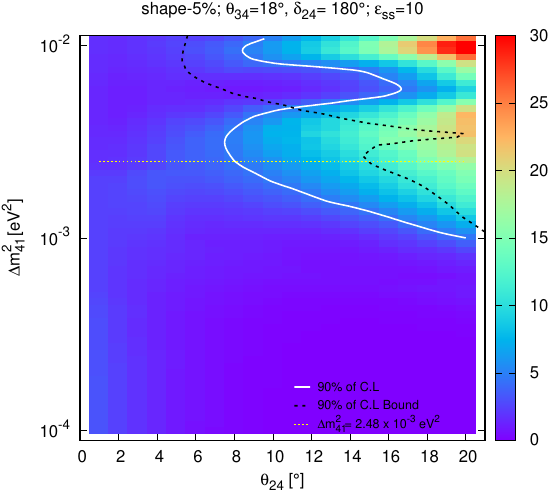}\\
    \includegraphics[width=0.4\linewidth]{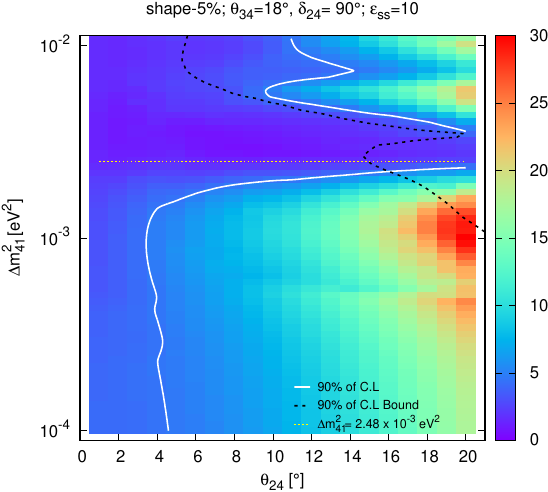}
    \includegraphics[width=0.4\linewidth]{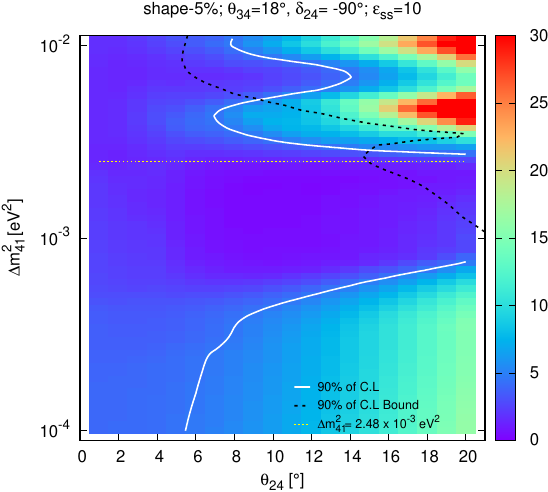}
    \caption{Projected DUNE-like sensitivity in the $\Delta m_{41}^2-\theta_{24}$ plane for $\epsilon_{ss}=10$,
    $\theta_{34}=18^\circ$, and $\delta_{24}=0,180^\circ, 90^\circ,-90^\circ$. Colors represent the $\chi^2$-map, and the solid white contour shows the reported 90\% C.L. sensitivity. The horizontal dotted line marks $\Delta m_{31}^2=2.48\times10^{-3}\,{\rm eV}^2$. The dashed black contour corresponds to the excluded region at 90\% confidence-level from NOvA~\cite{NOvA:2024imi,NOvA:2026ksk}, MINOS/MINOS+~\cite{MINOS:2016viw}, and T2K~\cite{T2K:2019efw} data. This line represents reference constraints from conventional \(3+1\) analyses, rather than exclusions established for the present scenario. }
    \label{fig:sensitivity_theta24_pos}
\end{figure}

Figure~\ref{fig:chi2} shows the resulting $\chi^2$ profile for $\epsilon_{ss}$, fixing the true value of the tau-sterile mixing angle to $\theta_{34}=18^\circ$, for three different true values of the sterile mass-squared difference $\Delta m_{41}^2=10^{-4},\,5\times10^{-4},\,10^{-3}\,{\rm eV}^2$, all below the atmospheric mass-squared difference shown in colors. The effect of the muon-sterile mixing angle is shown in the lines for the set of fixed true values $\theta_{24}=16^\circ,\,18^\circ,\,20^\circ$. The net effect of $\theta_{24}$ for each mass-splitting is depicted as a band. The upper (lower) panels correspond to two different values of the remaining physical Dirac CP-violating phase present in the sterile sector, whose true value is set to $\delta_{24}=0$ ($90^\circ$), while the left (right) panels show negative (positive) values of $\epsilon_{ss}$. The horizontal dashed and solid lines indicate the $\chi^2$-level corresponding to a significance of $3\sigma$ and $5\sigma$ (for 1 d.o.f), respectively. In all cases the minimum $\chi^2$ value is going to zero when $\epsilon_{ss} \to 0$, as expected in this kind of analysis with simulated data without statistical fluctuations.

For both signs of $\epsilon_{ss}$, the $\chi^2$ generally increases with the magnitude of the new matter interaction and tends to saturate at large $|\epsilon_{ss}|$.
A striking feature is the dependence of this limiting sensitivity on $\delta_{24}$ and $\Delta m_{41}^2$. For $\delta_{24}=0$, the largest $\chi^2$ values at large $|\epsilon_{ss}|$ are obtained for the smallest mass-squared splitting, $\Delta m_{41}^2=10^{-4}\,{\rm eV}^2$. In contrast, for $\delta_{24}=90^\circ$, the ordering is reversed and the largest values generally correspond to $\Delta m_{41}^2=10^{-3}\,{\rm eV}^2$. 

At intermediate values of $|\epsilon_{ss}|$, the dependence is not monotonic and differs between positive and negative couplings. Pronounced local minima and changes in slope appear, particularly for negative $\epsilon_{ss}$.  Together, these results demonstrate that the sensitivity to sterile-sector matter interactions depends on nontrivial correlations among $\epsilon_{ss}$, $\Delta m_{41}^2$, $\theta_{24}$, and $\delta_{24}$. Although subleading, the  $\epsilon_{ss}$ $\chi^2$-profiles are not completely symmetric around zero. In the following results, we consider benchmarks for $\epsilon_{ss}$ that differ in their absolute value to highlight this asymmetry.

\begin{figure}[t]
    \centering
    \includegraphics[width=0.4\linewidth]{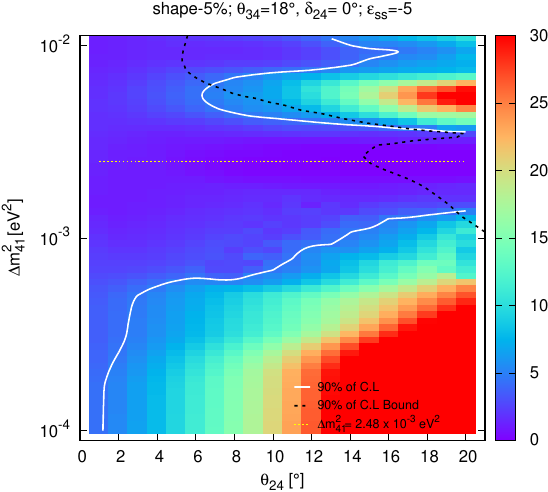}
    \includegraphics[width=0.4\linewidth]{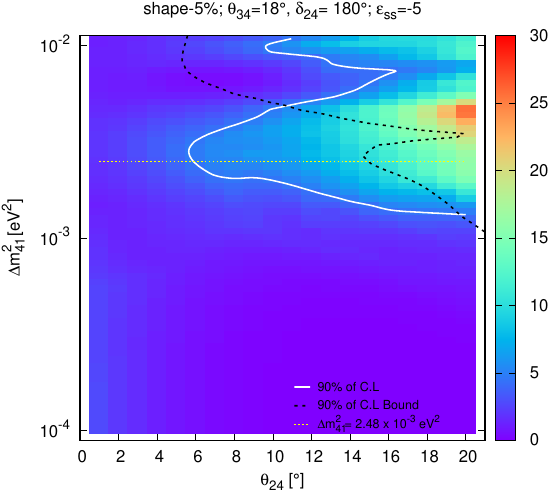}\\
    \includegraphics[width=0.4\linewidth]{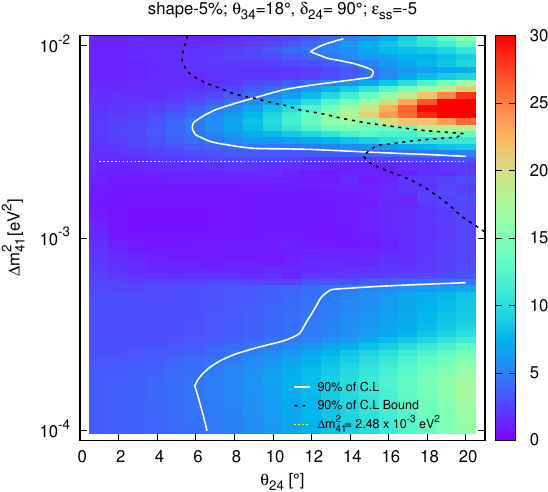}
    \includegraphics[width=0.4\linewidth]{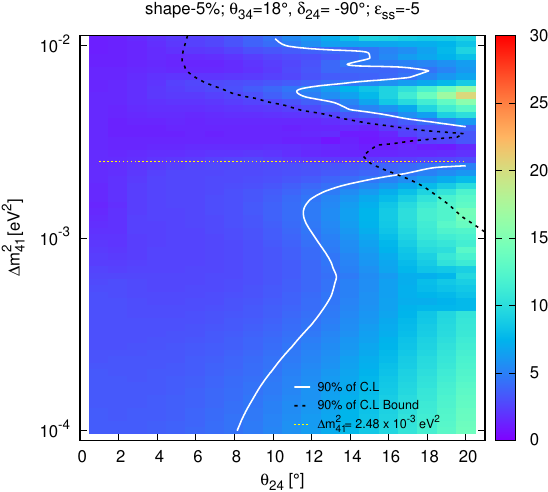}
    \caption{As in Fig.~\ref{fig:sensitivity_theta24_pos}, but for $\epsilon_{ss}=-5$.}
    \label{fig:sensitivity_theta24_neg}
\end{figure}

We next study the DUNE-like sensitivity to $\epsilon_{ss}$ (fixed) in the $\Delta m_{41}^2$-$\theta_{24}$ plane, fixing $\theta_{34}$ true value. Figures~\ref{fig:sensitivity_theta24_pos} and~\ref{fig:sensitivity_theta24_neg} show a $\chi^2$-map in the range $[0:30]$ for $\epsilon_{ss}=10$ and $\epsilon_{ss}=-5$, respectively. We fixed $\theta_{34}=18^\circ$ and considered CP-conserving as well as CP-violating values $\delta_{24}=0,180^\circ, 90^\circ,-90^\circ$ in the four panels.
The horizontal yellow dotted line indicates the atmospheric mass-squared difference $\Delta m_{31}^2=2.48\times10^{-3}\,{\rm eV}^2$, as a reference. The solid contour in white color corresponds to the sensitivity at a 90\% of C.L for 2~d.o.f.. 
The dotted line is the excluded region at 90\% C.L. reported by NOvA~\cite{NOvA:2024imi,NOvA:2026ksk}, MINOS/MINOS+~\cite{MINOS:2016viw}, and T2K~\cite{T2K:2019efw} experiments from their analysis of real data (not sensitivity) obtained for the standard 3+1 scenario without the sterile-neutrino matter interaction. This line represents reference constraints from conventional \(3+1\) analyses, rather than exclusions established for the present scenario.
Notice that for $\Delta m_{41}^2 \lesssim 1\times 10^{-3}\,\text{eV}^2$, the displayed experimental bounds do not constrain the considered range of $\theta_{24}$\footnote{IceCube observations~\cite{Denton:2018dqq} and upgrade projections~\cite{Cabrera:2025fmj} may also constrain and probe, respectively, the parameter space considered here. However, these results cannot be directly applied to our scenario without a dedicated analysis.}.  

The sensitivity exhibits a pronounced dependence on the sterile mass-squared splitting and the sterile CP-violating phase, somehow inherited from the oscillation amplitude cancellations reported in Ref.~\cite{Coloma:2017ptb} for the case $\epsilon_{ss}=0$. In particular, regions of reduced sensitivity appear for different values of $\delta_{24}$, reflecting the interference patterns discussed in Sec.~\ref{sec:prob}.

In the region where $\Delta m_{41}^2\ll\Delta m_{31}^2$, the sensitivity strongly depends on the sterile CP-violating phase. In particular, the region of sizeable $\chi^2$ visible for $\delta_{24}=0$ and sufficiently large $\theta_{24}$ is strongly reduced for $\delta_{24}=180^\circ$. 
Comparing Figs.~\ref{fig:sensitivity_theta24_pos} and \ref{fig:sensitivity_theta24_neg} demonstrates that the
sensitivity depends on the sign as well as the strength of the sterile-sector potential. 

\begin{figure}[t]
    \centering
    \includegraphics[width=0.4\linewidth]{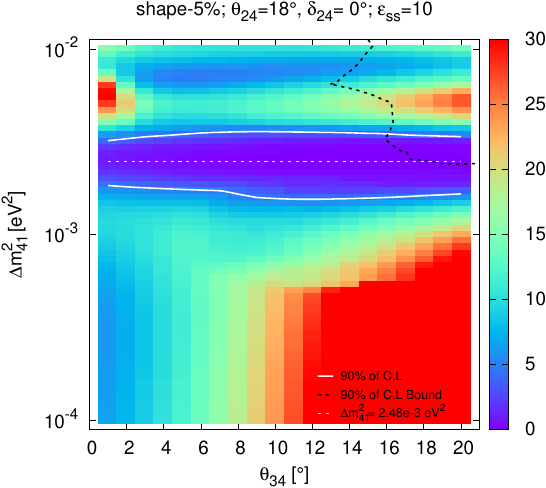}
    \includegraphics[width=0.4\linewidth]{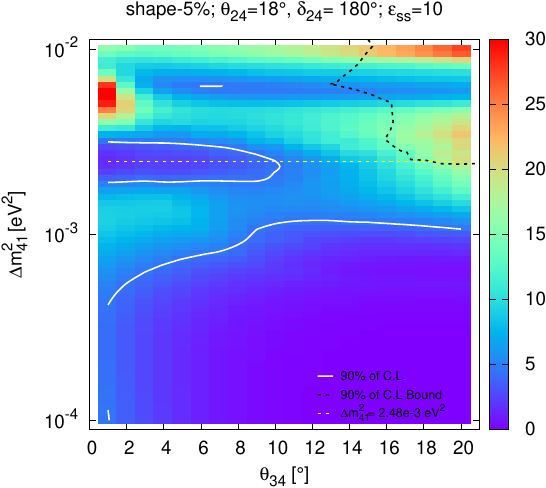}\\
    \includegraphics[width=0.4\linewidth]{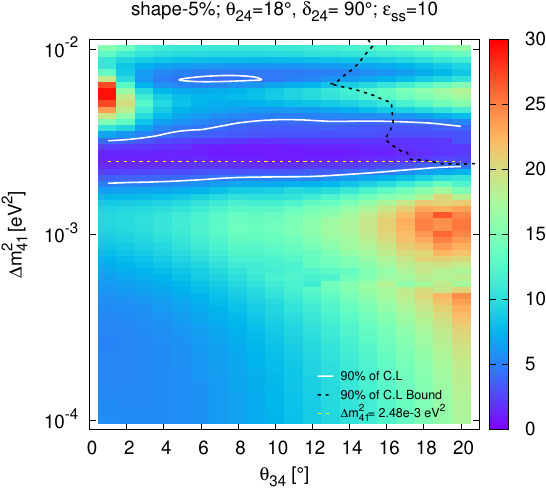}
    \includegraphics[width=0.4\linewidth]{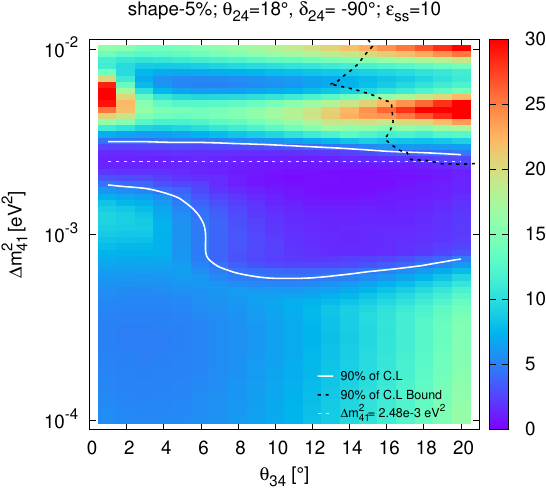}
    \caption{Projected DUNE sensitivity in the $\Delta m_{41}^2-\theta_{34}$ plane for $\epsilon_{ss}=10$,
    $\theta_{24}=18^\circ$, and $\delta_{24}=0,180^\circ, 90^\circ,-90^\circ$. Colors represent the $\chi^2$, and the solid contour shows the reported 90\% C.L. sensitivity. The horizontal line marks $\Delta m_{31}^2=2.48\times10^{-3}\,{\rm eV}^2$. The dashed contour corresponds to the excluded region at 90\% confidence-level from NOvA~\cite{NOvA:2024imi,NOvA:2026ksk}, MINOS/MINOS+~\cite{MINOS:2016viw}, and T2K~\cite{T2K:2019efw} data. This line represents reference constraints from conventional \(3+1\) analyses, rather than exclusions established for the present scenario. }
    \label{fig:sensitivity_theta34_pos}
\end{figure}

It is worth mentioning, however, that the sensitivity is determined from the reconstructed event distributions rather than from the oscillation probability at a fixed neutrino energy. The analysis accounts for the energy dependence of the DUNE neutrino flux, the detector response, and the reconstruction of the neutrino energy. In addition, the limited energy resolution at low energies is taken into account through the filtering procedure implemented in the simulation. Consequently, the detailed structure of the sensitivity contours results from the
convolution of the oscillation probabilities with the experimental response. Although the analytical expressions derived in the previous section provide insight into the underlying interference mechanisms, the precise locations and strengths of the sensitivity regions must be determined numerically, as shown in the $\chi^2$-maps.

Besides all the mentioned cancellations, and for the assumed exposure and level of systematic uncertainties, the DUNE-like experiment considered has an important potential to test the sterile-interaction strength in the parameter region $\Delta m_{41}^2 \lesssim 1\times 10^{-3}\,\text{eV}^2$ that appears in the $\chi^2$-maps in red color  (see Figs.~\ref{fig:sensitivity_theta24_pos} and \ref{fig:sensitivity_theta24_neg} ). Promising cases result for $\delta_{24}=0$ (for both $\epsilon_{ss}=10$ and $\epsilon_{ss}=-5$), while for $\delta_{24}=90^\circ$ only in the case of $\epsilon_{ss}=10$\footnote{Larger values of $|\epsilon_{ss}|$ have been considered in the literature~\cite{Brdar:2025azm,Chatterjee:2026ctb}.}.

\begin{figure}[t]
    \centering
    \includegraphics[width=0.4\linewidth]{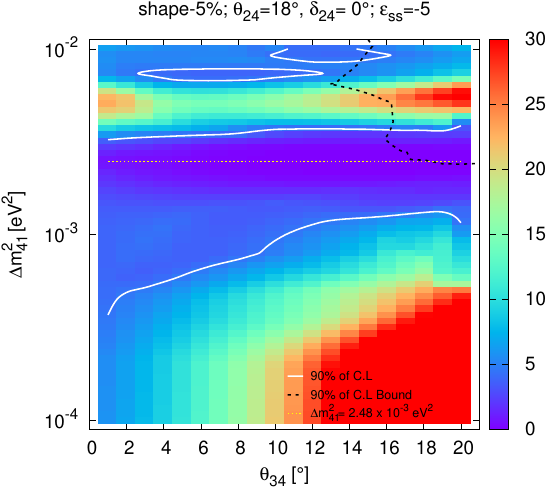}
    \includegraphics[width=0.4\linewidth]{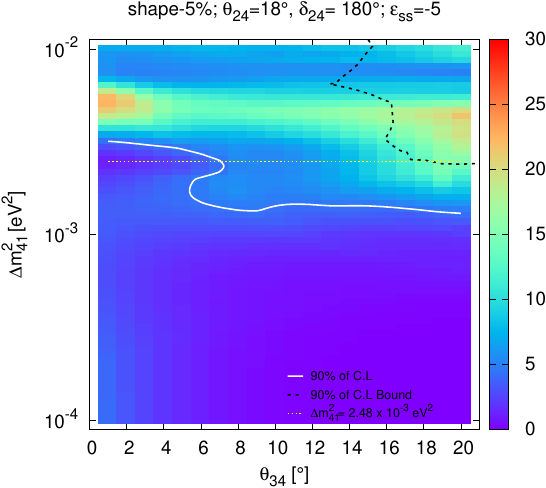}\\
    \includegraphics[width=0.4\linewidth]{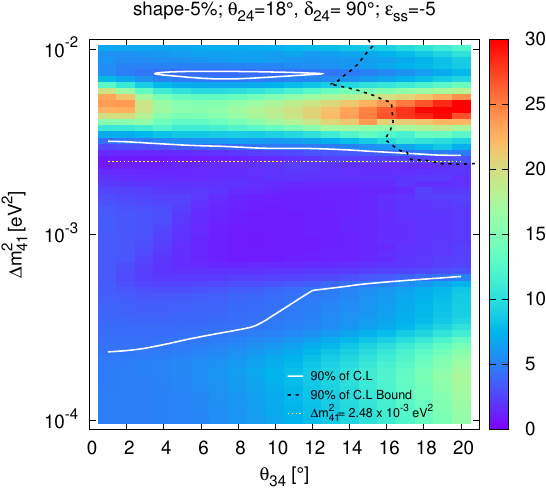}
    \includegraphics[width=0.4\linewidth]{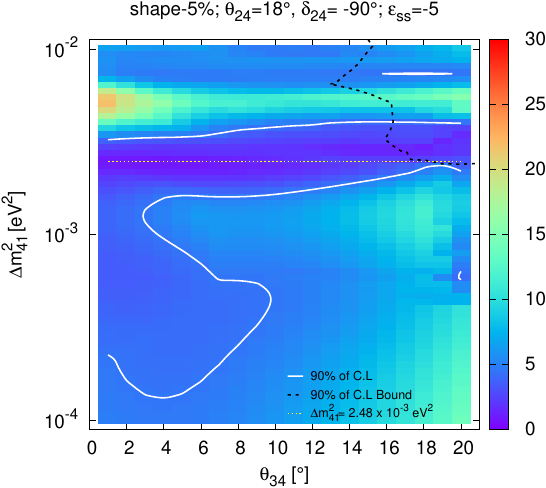}
    \caption{As in Fig.~\ref{fig:sensitivity_theta34_pos}, but for $\epsilon_{ss}=-5$.}
    \label{fig:sensitivity_theta34_neg}
\end{figure}

In Figures~\ref{fig:sensitivity_theta34_pos} and~\ref{fig:sensitivity_theta34_neg} we display the dependence of the sensitivity in the $\Delta m_{41}^2-\theta_{34}$ plane. The $\chi^2$-maps are displayed in the same $\chi^2$-range as in Figs.~\ref{fig:sensitivity_theta24_pos} and \ref{fig:sensitivity_theta24_neg} for the same reference values of $\epsilon_{ss}=10$ and $\epsilon_{ss}=-5$, respectively. In these cases, $\theta_{24}=18^\circ$ and the four values of $\delta_{24}=0,180^\circ, 90^\circ,-90^\circ$ are considered in the four panels.
The horizontal yellow dotted line indicates $\Delta m_{31}^2=2.48\times10^{-3}\,{\rm eV}^2$, as a reference. The solid white contour corresponds to the reported 90\% confidence-level sensitivity, while the dashed black contour corresponds to the excluded region at 90\% confidence-level from NOvA~\cite{NOvA:2024imi,NOvA:2026ksk}, MINOS/MINOS+~\cite{MINOS:2016viw}, and T2K~\cite{T2K:2019efw} data. 

Similar to the case where for $\theta_{24}$ shown in Figs.~\ref{fig:sensitivity_theta24_pos} and \ref{fig:sensitivity_theta24_neg}, oscillation amplitude cancellations appear for some of the $\delta_{24}$ values. There is an important potential to test the sterile-interaction strength in the parameter region $\Delta m_{41}^2 \lesssim 1\times 10^{-3}\text{eV}^2$ that appears in the $\chi^2$-maps in red color for $\delta_{24}=0$ (for both $\epsilon_{ss}=10$ and $\epsilon_{ss}=-5$), while for $\delta_{24}=90^\circ$ only in the case of $\epsilon_{ss}=10$. 

An important caveat concerns the compatibility of the regions of high projected
DUNE sensitivity in Figs.~\ref{fig:sensitivity_theta24_pos}-\ref{fig:sensitivity_theta34_neg} with solar-neutrino observations. Active--sterile
mixing, together with an additional sterile-sector matter potential, can modify
flavor conversion in the Sun and lead to significant departures from the
standard three-flavor electron-neutrino survival probability
\cite{Pospelov:2011ha,deHolanda:2010am,Kopp:2014fha,Liao:2014ola,Chatterjee:2026ctb}, 
 in particular at the region $\Delta m^2_{41}\lesssim 10^{-4}\, \text{eV}^2$. 
Measurements of low-energy $pp$, $^7\mathrm{Be}$, and $pep$ solar neutrinos by Borexino~\cite{BOREXINO:2018ohr}, together with high-energy $^8\mathrm{B}$ measurements by SNO~\cite{SNO:2011hxd} and Super-Kamiokande~\cite{Super-Kamiokande:2023jbt}, may therefore restrict some of these parameter regions. However, a quantitative assessment requires consistent four-flavor solar propagation and a treatment of the measured event rates, including their dependence on active--sterile conversion and, where relevant, additional neutrino scattering channels. In particular, survival probabilities inferred under standard-interaction assumptions cannot always be applied directly to the present model. We leave such a dedicated solar-neutrino analysis for future work and emphasize that regions of high DUNE sensitivity are not necessarily free from existing solar-neutrino constraints.

\section{The baryonic sterile neutrino model}\label{sec:Model}
\begin{figure}[t]
    \centering
    \includegraphics[width=0.15\linewidth]{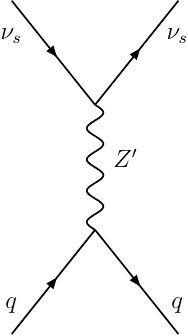}
    \caption{Schematic $Z'$-mediated scattering of the sterile neutrino $\nu_s$ off quarks. 
    The sterile neutrino couples with strength $g_B q_s$, while the quark couples with strength $g_B/3$.}
    \label{fig:sterile_quark_scattering}
\end{figure}

We consider a minimal extension of the SM containing a light
sterile left-handed neutrino $\nu_s$ charged under a new abelian gauge symmetry. 
As a representative benchmark, we identify the new gauge symmetry with baryon number $U(1)_B$~\cite{Gondolo:2011eq, Pospelov:2011ha, Karagiorgi:2012kw, Kopp:2014fha}. 
In this realization, all the quarks carry a nonvanishing charge under the new symmetry, whereas the active leptons remain neutral.
Since the sterile neutrino has a baryonic charge, it can interact with ordinary matter through the exchange of the new gauge boson $Z'$ (see Fig.~\ref{fig:sterile_quark_scattering}). %

\subsection{Model setup}
\label{sec:model_setup}

Working in a basis in which the kinetic terms of the neutral gauge bosons are canonically normalized, the relevant part of the Lagrangian is given by\footnote{We focus on the direct baryonic interaction and neglect the additional matter couplings that may arise from kinetic mixing.}
\begin{align} \label{eq:Lag}
    \mathcal{L} \supset\,&\, -\frac{1}{4}F'_{\mu\nu}F'^{\mu\nu}
    +\frac{1}{2}m_{Z'}^2Z'_\mu Z'^{\mu}
    +i\bar{\nu}_s\gamma^\mu\partial_\mu\nu_s-g_{B}\,J_{B}^\mu\,Z'_\mu\,,
\end{align}
where $F'_{\mu\nu}$ denotes the field-strength tensor of the baryonic
gauge field,  $m_{Z'}$ its mass, and $g_B$ is the new gauge coupling. The associated baryonic current receives contributions from both the sterile neutrino and the SM quarks, 
\begin{align}
J_B^\mu =
q_{s}\, \bar\nu_s \gamma^\mu \nu_s + \sum_{i=1,2,3}\left[\frac{1}{3} \bar{Q}_{iL} \gamma^\mu Q_{iL}+ \frac{1}{3}\bar{u}_{iR} \gamma^\mu u_{iR} + \frac{1}{3}\bar{d}_{iR} \gamma^\mu d_{iR}\right], 
\label{eq:baryonic_current}
\end{align}
with $q_s$ being the baryon charge of the sterile neutrino and the factor 1/3 corresponding to the baryon number of each quark.
In the following, we focus on the direct baryonic interaction mediated by the
$Z'$, since it is responsible for the additional matter potential relevant to
the neutrino-oscillation phenomenology studied in this work.

The active--sterile mixing required for the oscillation phenomenology can be generated through an extended neutrino mass sector, with appropriate gauge-charge assignments and symmetry-breaking interactions\footnote{A simple realization can be obtained by augmenting the particle content with at least three heavy right-handed neutrinos, which couple to both the active neutrinos and the sterile state~\cite{Pospelov:2011ha, Kopp:2014fha}.}. Its detailed realization is not relevant for the oscillation phenomenology considered here.  
It is important to highlight that, with only the SM fermion content, the $U(1)_B$ gauge symmetry is anomalous. A fully anomaly-free realization consequently requires the introduction of additional chiral fermions carrying suitable $U(1)_B$ quantum numbers. Explicit anomaly-free constructions of this type can be found in
Refs.~\cite{FileviezPerez:2010gw,Duerr:2013dza}. We assume that these additional fermions are sufficiently heavy and that their mixing with the SM and sterile neutrinos is negligible. They therefore play no direct role in the low-energy oscillation phenomenology considered here, while ensuring the consistency of the underlying gauge theory.

\subsection{Effective matter interaction}
The interaction introduced in Eq.~\eqref{eq:Lag} induces a coherent forward-scattering potential for sterile neutrinos propagating through matter. To derive the corresponding effective interaction, we consider the contact-interaction regime, in which the characteristic momentum transfer satisfies $|q^2| \ll m_{Z'}^2$, and therefore the $Z'$ mediator can be integrated out. 

Considering a matter fermion $f$ carrying charge $q_f$ under $U(1)_B$, the resulting four-fermion interaction reads
\begin{align}
\mathcal{L}_{\rm eff}=
-\frac{g_B^2}{m_{Z'}^2}\sum_{f=u,d}\left( \bar{\nu}_s \gamma^\mu \nu_s \right) \left( \bar{f} \gamma_\mu f \right)\, q_s \, q_f.
\end{align}
This interaction can be matched onto the neutral-current nonstandard-interaction para\-metrization
\begin{align}
\mathcal{L}_{\nu}=-\sqrt{2} G_F \sum_{f=u,d} \epsilon_{ss}^{f}\left( \bar{\nu}_s \gamma^\mu \nu_s \right) \left( \bar{f} \gamma_\mu f \right).
\end{align}
At tree level, this matching gives
\begin{align}
\epsilon_{ss}^{f}=
\frac{g_B^2}{\sqrt{2} G_F m_{Z'}^2}
\, q_s \, q_f. 
\end{align}
The effective sterile-neutrino matter interaction parameter relevant for neutrino propagation is obtained by summing over the fermion species present in the medium and normalizing their number densities to the nucleon density,
\begin{align}
\epsilon_{ss}=\sum_{f=u,d}\frac{N_f}{N_{\rm nucl}}\, \epsilon_{ss}^{f}.
\end{align}
The up- and down-quark number densities are related to the proton and neutron
densities through $N_u = 2N_p + N_n$ and $N_d = N_p + 2N_n$, with the electric neutrality of ordinary matter implying $N_p = N_e$. Introducing the effective parameters $\epsilon_{ss}^p =2\epsilon_{ss}^u + \epsilon_{ss}^d$ and $\epsilon_{ss}^n = \epsilon_{ss}^u + 2\epsilon_{ss}^d$, the sterile-neutrino matter interaction parameter can then be written as
\begin{align}
\epsilon_{ss}&=\frac{N_u\,\epsilon_{ss}^u + N_d\,\epsilon_{ss}^d}{N_{\rm nucl}}= \frac{N_p\,\epsilon_{ss}^p + N_n\,\epsilon_{ss}^n}{N_{\rm nucl}}. 
\end{align}
Since $q_u=q_d=1/3$, it follows that $\epsilon_{ss}^u=\epsilon_{ss}^d$ and $\epsilon_{ss}^p=\epsilon_{ss}^n$, and therefore 
\begin{align}
\epsilon_{ss}=\frac{g_B^2\, q_s}{\sqrt{2}\,G_F\,m_{Z'}^2}.
\label{eq:eps}
\end{align}
From this, the effective Lagrangian at low energies associated with the baryonic interaction between nucleons and the sterile neutrino matches Eq.~\eqref{eq:Leff}. 

\subsection{Constraints on the effective parameter \texorpdfstring{$\epsilon_{ss}$}{ε\string_ss}}
Searches for new vector mediators at colliders and fixed-target
experiments constrain baryonic gauge interactions, as discussed
in Refs.~\cite{Dror:2017ehi, Dror:2017nsg, Ilten:2018crw, Baruch:2022esd}.
Since their sensitivity depends on the mediator mass, gauge
coupling, sterile-neutrino charge, and decay properties, these
searches do not directly translate into a bound on
$|\epsilon_{ss}|$ independent of the underlying model parameters.
The limits considered here restrict part of the parameter space
relevant to our analysis considering a DUNE-like experiment while leaving room for sizeable
matter effects.

\begin{figure}%
    \centering
    \includegraphics[width=0.49\textwidth]{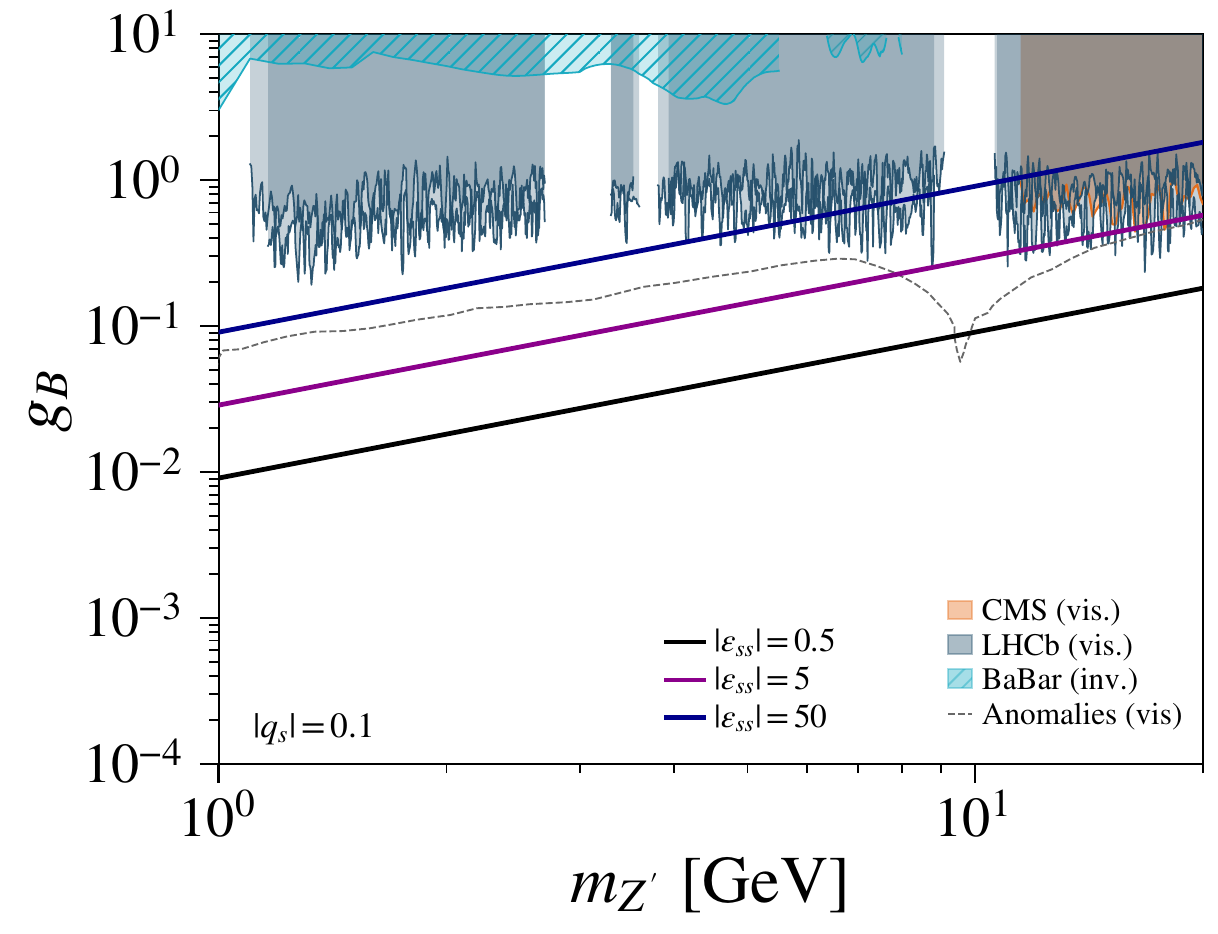}
    \includegraphics[width=0.49\textwidth]{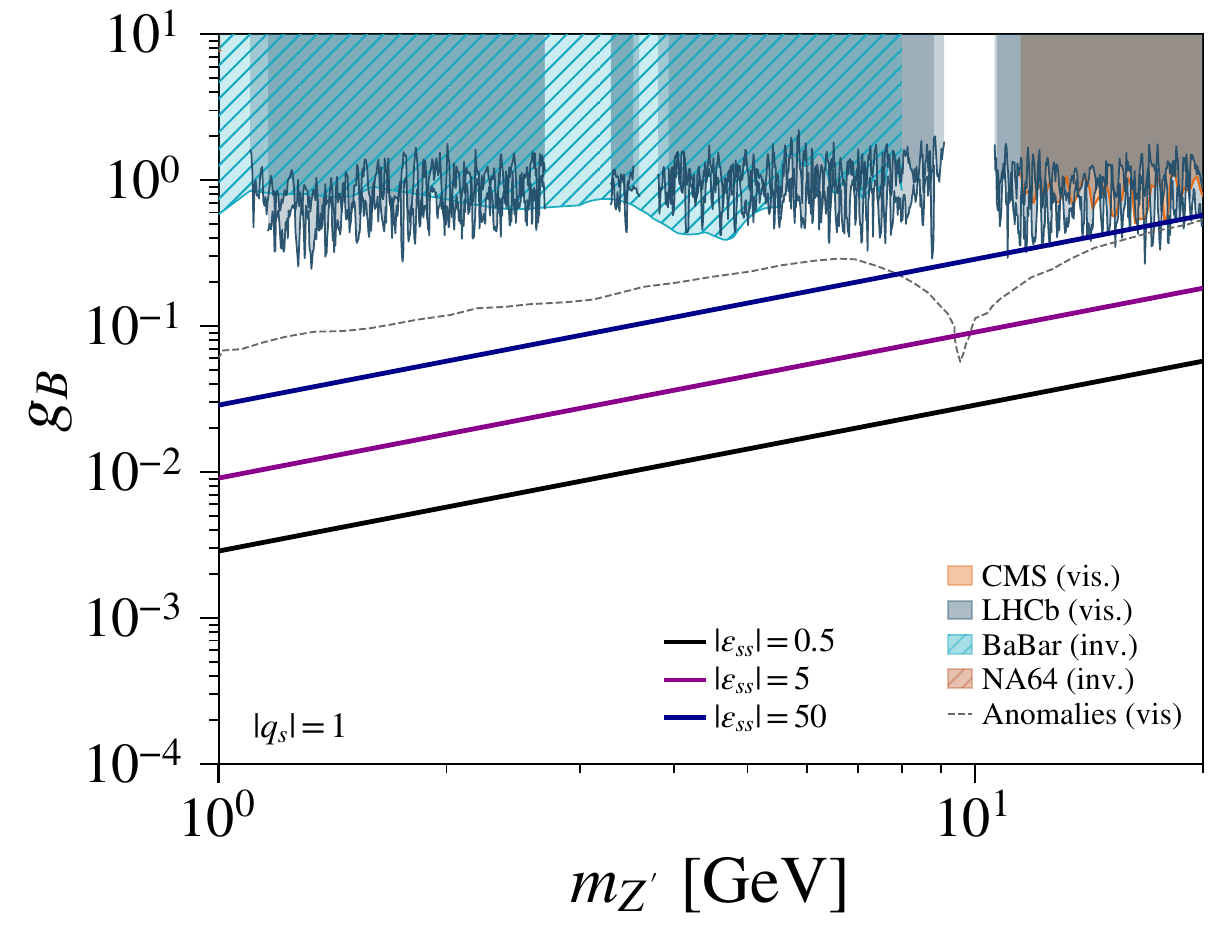}
    \caption[Constraints in the $(m_{Z'},g_B)$ plane]{
         Constraints in the $(m_{Z'},g_B)$ plane for $|q_s|=0.1$ (left panel) and $1$ (right panel). The black, magenta, and dark blue solid lines correspond to $|\epsilon_{ss}|=0.5$, $5$, and $50$, respectively. The colored shaded regions show existing visible and invisible search limits reinterpreted with the additional light-neutrino decay width using {\tt DarkCast}~\cite{Ilten:2018crw, Baruch:2022esd}. The gray dashed curves labeled \emph{Anomalies (vis)} are external reference bounds obtained without this additional invisible width; their applicability is discussed in the text.}
    \label{fig:constraints_three_panels}
\end{figure}

As follows from Eq.~\eqref{eq:eps}, the gauge coupling $g_B$ grows linearly
with the mediator mass at fixed $|\epsilon_{ss}|$ and $|q_s|$,
whereas at fixed mass its dependence is proportional to
$\sqrt{|\epsilon_{ss}|/|q_s|}$.
In Fig.~\ref{fig:constraints_three_panels}, we use this relation
to compare the parameter combinations corresponding to
$|\epsilon_{ss}|=0.5$, $5$, and $50$ with existing constraints
on the baryonic vector mediator, taking $|q_s|=0.1$ and $1$
from left to right panels respectively.
The chosen $|\epsilon_{ss}|$ benchmarks lie within the range of matter
interactions considered in the analysis of the DUNE-like experiment presented in the previous Section, successive benchmarks differ by a factor of $\sqrt{10}$ in $g_{B}$ at fixed mediator mass and charge.
To examine how mediator searches restrict the realizations
of these matter interactions, we focus on the mass range $1\leq m_{Z'}/\mathrm{GeV}\leq20$, with the coupling axis
starting at $g_B=10^{-4}$, since rare-meson, fixed-target,
and missing-energy searches already strongly constrain the
relevant parameter space at lower
masses~\cite{Dror:2017ehi, Dror:2017nsg, Ilten:2018crw, Baruch:2022esd,  Foguel:2022ppx}.

The light sterile sector affects the mediator constraints through its contribution to the invisible decay width. The colored shaded regions in Fig.~\ref{fig:constraints_three_panels} are obtained by reinterpreting existing experimental searches with {\tt DarkCast}~\cite{Ilten:2018crw, Baruch:2022esd}, including the additional decay channels into light neutrinos.
The labels ``vis.'' and ``inv.'' identify the final visible or invisible states probed by each experiment, while the relative importance of visible and invisible decays follows from the calculated partial widths. 

Increasing $|q_s|$ affects both the benchmark lines and the experimental limits. At fixed $g_B$ and $m_{Z'}$, the neutrino width grows as $|q_s|^2$, while the visible partial widths are unchanged. The smaller visible branching fractions may slightly weaken visible searches, whereas the sensitivity of invisible searches generally increases until the invisible branching fraction approaches unity. 
At the same time, increasing the sterile charge shifts a given matter-interaction benchmark towards smaller values of $g_B$, and therefore away from the direct-search exclusions. For $|q_s|=0.1$, the strongest benchmark, $|\epsilon_{ss}|=50$, intersects the LHCb and CMS excluded regions, while $|\epsilon_{ss}|=5$ is also constrained at larger mediator masses. For $|q_s|=1$, the direct-search bounds mainly affect the larger values of $|\epsilon_{ss}|$ and only towards the upper part of the mass range.  
Thus, the compatibility of sizable matter effects with existing mediator searches depends sensitively not only on $m_{Z'}$, but also on the sterile-state charge $q_s$. The gray dashed ``Anomalies (vis)'' curves are taken from Ref.~\cite{Ilten:2018crw} and are shown only as reference bounds. Since they correspond to a scenario without the additional invisible decay channels present in our model, they have not been fully reinterpreted for our setup. They nevertheless indicate that additional constraints may affect the parameter space relevant for the DUNE-like analysis.

Finally, coherent elastic neutrino--nucleus scattering (CE$\nu$NS) provides additional tests of this scenario. Recent measurements of solar-neutrino-induced nuclear recoils in dark-matter detectors already constrain new neutrino interactions~\cite{Blanco-Mas:2024ale,DeRomeri:2026prc} and may provide relevant sensitivity to light mediators. Signals from light baryonic neutrinos have been studied in Refs.~\cite{Harnik:2012ni,Pospelov:2012gm}, while Ref.~\cite{Alonso-Gonzalez:2023tgm} considers MeV-scale sterile neutrinos produced through inelastic up-scattering, $\nu_\alpha A\to\nu_4 A$. These results address different oscillation or scattering regimes and cannot be transferred to our benchmarks by a simple rescaling of the published bounds. Although Ref.~\cite{DeRomeri:2026prc} includes solar propagation effects in a three-active-neutrino framework, our setup requires the full $3+1$ evolution and a consistent calculation of the recoil spectrum. A consistent implementation of these constraints consequently requires a dedicated treatment for both neutrino propagation and scattering in our specific setup. We therefore do not include these bounds in Fig.~\ref{fig:constraints_three_panels} and leave a dedicated analysis of solar-neutrino scattering in this scenario to future work.

\section{Conclusions}\label{sec:conclusions}
In parallel to the standard physics program, several beyond the Standard Model physics searches can be pursued at near future long-baseline neutrino oscillation experiments. In this work, we have focused on the case of a sub-eV sterile neutrino endowed with a new interaction to ordinary matter, which modifies the neutrino propagation Hamiltonian. 
In addition to the long baseline, experimental capabilities such as a broad energy spectrum, energy resolution, and a discrimination power between neutral current and charged current events are required. 
The particular spectral-like features identified at the probability level were exploited in our sensitivity analysis using neutral-current events in a DUNE-like experimental setup. 
Despite the amplitude cancellations present at the probability level, we found that there is a potential to probe the sterile interaction strength in the region $\Delta m^2_{41}\lesssim 10^{-3}\,\text{eV}^2$, for values of the sterile-active mixing of $\theta_{24}\lesssim 20^\circ$ and $\theta_{34}\lesssim 20^\circ$. 
We found that a DUNE-like experiment, with a bulk shape-like systematical uncertainties of 5\% and under the benchmark configurations, is  sensitive to $\epsilon_{ss}\gtrsim 10$ (and $\epsilon_{ss}\lesssim -20$) with a significance $\gtrsim3\sigma$ for $\delta_{24}=0$ and $\delta_{24}=90^\circ$, with sterile mixing angles of $\theta_{24},\theta_{34}\gtrsim 16^\circ$, as shown in Fig.~\ref{fig:chi2}.

The sterile-neutrino interaction with ordinary matter can be mediated by a $U(1)_{B}$ gauge boson $Z'$ that couples to quarks and to the sterile neutrino. This realization relates the effective parameter $\epsilon_{ss}$ as a function of the $Z^{'}$ boson mass and the gauge coupling $g_{B}$. 
We used existing collider and fixed-target limits in the $(m_{Z^{'}},g_{B})$ plane to provide complementary tests of this realization, finding that they already restrict representative values of $\epsilon_{ss}$
relevant to the analysis of a DUNE-like experiment.

\textbf{Note added:} This work represents the views of the authors and not of the DUNE Collaboration as a whole.

\section*{Acknowledgments}
C.A. is supported by ANID Chile FONDECYT grant No.1231248 and ANID CCTVal CIA250027. D.V.F thanks the hospitality of USM-CCTVaL, and C. Arbel\'aez for the invitation, during a visit where this project started.
O.Z. has been partially supported by Sostenibilidad-UdeA, the UdeA/CODI Grants 2022-52380, 2024-76476 and 2024-76711. 

\providecommand{\href}[2]{#2}\begingroup\raggedright\endgroup

\end{document}